\documentclass[twocolumn,twocolappendix]{aastex701}
\shortauthors{Oakes et al.}
\shorttitle{CO density profiles in NGC~253} 
\graphicspath{{./}{figures/}}

\usepackage{amsmath}
\usepackage{hyperref}
\usepackage{textcomp}

\newcommand{\ha}{H$\alpha$}
\newcommand{\hii}{H\textsc{ii}}
\newcommand{\msun}{$\mathrm{M_\odot}$}
\newcommand{\twco}{$^{12}$CO}
\newcommand{\twcoto}{$^{12}$CO(2--1)}
\newcommand{\thco}{$^{13}$CO}
\newcommand{\thcoto}{$^{13}$CO(2--1)}
\defcitealias{Oakes:2025}{O25}

\begin{document}

\title{The Imprint of Star Formation Seen on Parsec-scale Molecular Gas Profiles in NGC~253}


\newcommand{\UConn}{\affiliation{Department of Physics, University of Connecticut, 196A Auditorium Road, Storrs, CT 06269, USA}}

\newcommand{\Alberta}{\affiliation{Department of Physics, University of Alberta, Edmonton, Alberta, T6G 2E1, Canada}}

\newcommand{\ANU}{\affiliation{Research School of Astronomy and Astrophysics, Australian National University, Canberra, ACT 2611, Australia}}

\newcommand{\OSU}{\affiliation{Department of Astronomy, The Ohio State University, 180 West 18th Avenue, Columbus, OH 43210, USA}}

\newcommand{\CCAPP}{\affiliation{Center for Cosmology and Astroparticle Physics (CCAPP), 191 West Woodruff Avenue, Columbus, OH 43210, USA}}

\newcommand{\ESOcl}{\affiliation{European Southern Observatory (ESO), Alonso de Córdova 3107, Casilla 19, Santiago 19001, Chile}} 

\newcommand{\ESO}{\affiliation{European Southern Observatory (ESO), Karl-Schwarzschild-Stra{\ss}e 2, 85748 Garching, Germany}} 

\newcommand{\IRAP}{\affiliation{IRAP/OMP/Universit\'e de Toulouse, 9 Av. du Colonel Roche, BP 44346, F-31028 Toulouse cedex 4, France}}

\newcommand{\JBCA}{\affiliation{UK ALMA Regional Centre Node, Jodrell Bank Centre for Astrophysics, Department of Physics and Astronomy, The University of Manchester, Oxford Road, Manchester M13 9PL, UK}}

\newcommand{\IPM}{\affiliation{School of Astronomy, Institute for Research in Fundamental Sciences (IPM), Tehran, P.O. Box 19395-5531, Iran}}

\newcommand{\UoA}{\affiliation{Department of Physics, University of Arkansas, 226 Physics Building, 825 West Dickson Street, Fayetteville, AR 72701, USA}}

\newcommand{\DRAO}{\affiliation{Dominion Radio Astrophysical Observatory, Herzberg Astronomy \& Astrophysics, National Research Council Canada, 717 White Lake Rd., Kaleden, BC, V0H 1K0, Canada}}

\newcommand{\NRAO}{\affiliation{National Radio Astronomy Observatory, 520 Edgemont Road, Charlottesville, VA 22903, USA}}

\newcommand{\UBonn}{\affiliation{Argelander-Institut f\"ur Astronomie, Universit\"at Bonn, Auf dem H\"ugel 71, 53121 Bonn, Germany}}

\newcommand{\NCRA}{\affiliation{National Centre for Radio Astrophysics, Tata Institute of Fundamental Research, Pune University Campus, Post Bag 3, Ganeshkhind, Pune, 411007, India}}

\newcommand{\NEU}{\affiliation{Department of Physics, Northeastern University, 110 Forsyth St, Boston, MA 02115, USA}}

\newcommand{\UHD}{\affiliation{Universit\"{a}t Heidelberg, Zentrum f\"{u}r Astronomie, Institut f\"{u}r Theoretische Astrophysik, Albert-Ueberle-Str.\ 2, 69120 Heidelberg, Germany}}

\newcommand{\UVA}{\affiliation{Astronomy Department, University of Virginia, P.O. Box 400325, Charlottesville, VA, 22904, USA}}

\newcommand{\Gent}{\affiliation{Department of Physics and Astronomy, Universiteit Gent, Proeftuinstraat 86, 9000 Gent, Belgium}}

\newcommand{\Algoma}{\affiliation{Department of Computer Science and Mathematics, Algoma University, 1520 Queen St. E, Sault Ste. Marie, ON P6A 2G4, Canada}}

\newcommand{\Stockholm}{\affiliation{Department of Astronomy, Oskar Klein Centre, Stockholm University, AlbaNova University Centre, SE-106 91 Stockholm, Sweden}}

\newcommand{\MPIfR}{\affiliation{Max-Planck-Institut f\"ur Radioastronomie, Auf dem H\"ugel~69, 53121 Bonn, Germany}}

\newcommand{\Tamkang}{\affiliation{Department of Physics, Tamkang University, No.151, Yingzhuan Road, Tamsui District, New Taipei City 251301, Taiwan}}

\newcommand{\MPIA}{\affiliation{Max Planck Institut f\"ur Astronomie, K\"onigstuhl 17, 69117 Heidelberg, Germany}}

\newcommand{\NAOJ}{\affiliation{National Astronomical Observatory of Japan, 2-21-1 Osawa, Mitaka, Tokyo 181-8588, Japan}}

\newcommand{\DYNAVERSE}{\affiliation{Cluster of Excellence DYNAVERSE}}


\suppressAffiliations

\author[0000-0002-0119-1115]{Elias~K.~Oakes}
\email{elias.oakes@uconn.edu}
\UConn

\author[0000-0001-5310-467X]{Christopher~M.~Faesi}
\email{cfaesi@uconn.edu}
\UConn

\author[0000-0002-6187-4866 ]{Rebecca~McClain}
\email{mcclain.378@buckeyemail.osu.edu}
\OSU

\author[0000-0002-2545-1700]{Adam~K.~Leroy}
\email{leroy.42@osu.edu}
\OSU
\CCAPP

\author[0000-0002-5204-2259]{Erik~Rosolowsky}
\email{rosolowsky@ualberta.ca}
\Alberta

\author[0000-0002-8549-4083]{Enrico~Congiu}
\email{econgiu@eso.org}
\ESOcl

\author[0000-0002-5503-6399]{Annie~Hughes}
\email{annie.hughes@irap.omp.eu}
\IRAP

\author[0000-0002-8553-1964]{Amirnezam~Amiri}
\email{amirnezamamiri@gmail.com}
\IPM
\UoA

\author[0000-0003-0410-4504]{Ashley~T.~Barnes}
\email{ashley.barnes@eso.org}
\ESO

\author[0000-0003-0166-9745]{Frank~Bigiel}
\email{bigiel@astro.uni-bonn.de}
\UBonn
\DYNAVERSE

\author[0000-0001-8241-7704]{Ryan~Chown}
\email{ryan.chown@algomau.ca}
\Algoma

\author[0000-0001-6498-2945]{Dario~Colombo}
\email{dcolombo@uni-bonn.de}
\UBonn
\MPIfR

\author[0000-0002-2199-0977]{Helena~Faustino~Vieira}
\email{helena.faustinovieira@astro.su.se}
\Stockholm

\author[0000-0001-6708-1317]{Simon~C.~O.~Glover}
\email{glover@uni-heidelberg.de}
\UHD

\author[0000-0002-3247-5321]{Kathryn~Grasha}
\email{kathryn.grasha@anu.edu.au}
\ANU

\author[0009-0003-9547-0952]{Eric~Habjan}
\email{habjan.e@northeastern.edu}
\NEU

\author[0000-0003-0618-8473]{Hao~He}
\email{hhe@astro.uni-bonn.de}
\UBonn

\author[0000-0002-4663-6827]{Remy~Indebetouw}
\email{remy@virginia.edu}
\UVA
\NRAO

\author[0000-0001-9605-780X]{Eric~W.~Koch}
\email{koch.eric.w@gmail.com}
\DRAO

\author[0000-0001-6615-5492]{Sushma~Kurapati}
\email{sushma@ncra.tifr.res.in}
\NCRA

\author[0000-0002-6118-4048]{Sharon~Meidt}
\email{sharon.vanderwel@ugent.be}
\Gent

\author[0000-0002-1370-6964]{Hsi-An~Pan}
\email{hapan@gms.tku.edu.tw}
\Tamkang

\author[0000-0002-9333-387X]{Sophia~K.~Stuber}
\email{astro@sophiastuber.de}
\MPIfR
\NAOJ

\author[0000-0002-0012-2142]{Thomas~G.~Williams}
\email{thomas.g.williams@manchester.ac.uk}
\JBCA

\correspondingauthor{Elias~K.~Oakes}
\email{elias.oakes@uconn.edu}

\collaboration{all}{(PHANGS Collaboration)}

\begin{abstract}
    The internal density structure of molecular clouds governs where, when, and how efficiently stars form, but has rarely been measured directly on few-parsec scales. Here, we present radial intensity profiles of 215 resolved molecular gas peaks in the nearby star-forming spiral NGC~253, measured from ALMA \twcoto\ observations at 7~pc resolution across a $1.4\times5.6~\mathrm{kpc}$ field in the disk. Stacking the background-subtracted profiles reveals a characteristic two-component form. The inner profile (with density power-law index $\alpha_\mathrm{in}=1.65^{+0.02}_{-0.05}$, underestimated by $\lesssim$0.3 given opacity effects) matches predictions for self-gravitating collapse and sub-parsec scale observations, but steepens to $\alpha_\mathrm{out}\approx2.7$ at larger radii. This steepening is largely geometric, as the stacked peaks reach an elongated aspect ratio of $q=2.4^{+0.1}_{-0.2}$ by $r=30$~pc, with a milder steepening along their major axes. To test how star formation and feedback reshape this structure, we compare the CO profiles to spatially matched VLT/MUSE \ha\ and JWST/MIRI 21~\micron\ imaging of the ionized and dusty interstellar medium (ISM), a combination previously not available beyond the Local Group at these scales. Peaks near \ha\ and 21~\micron\ emission are systematically brighter in CO at all radii, yet their normalized median profile shapes appear unchanged. Their degree of disruption, however, does vary: scatter, asymmetry, and elongation all increase modestly with \ha\ association, with similar but much weaker trends for 21~\micron. The imprint of star formation thus disturbs the regularity of these structures while leaving their median shape intact, with the 21~\micron\ vs. \ha\ contrast hinting at a sequence sampled from embedded to exposed star formation. 
\end{abstract}


\section{Introduction}
\label{sec:intro}

\setcounter{footnote}{0}

The ability of gas to form stars fundamentally depends on the internal density and dynamical structure of molecular clouds \citep{Kennicutt:2012, Krumholz:2014b, Schinnerer:2024}. A cloud's radial density profile encodes this arrangement. It is set by the balance between self-gravity and the support supplied by turbulence, magnetic fields, and thermal pressure \citep{McKee:2007, Crutcher:2012, Padoan:2014}, as well as by the disruptive action of stellar feedback \citep{Dale:2014, Krumholz:2014a}. The shape of the molecular gas density profile is therefore among the most informative diagnostics of cloud physics. 

To describe the density profiles within individual gas structures, theoretical models generally invoke power-law density distributions of the form $\rho(r) \propto r^{-\alpha}$ with a slope set by the dominant physics: gravitational collapse drives $\alpha\approx1.5$--2 \citep{Shu:1977, Naranjo-Romero:2015, Vazquez-Semadeni:2019, Gomez:2021}, while pressure and magnetic support can flatten the profile toward $\alpha=1$. These are typically scale-free solutions calibrated at the $\lesssim1$~pc scales of protostellar cores, but the profile shape at few-parsec scales also has direct consequences for how stars form, for example by setting the star formation efficiency per free-fall time \citep{Federrath:2013, Burkhart:2018, Meidt:2025, Zamora-Aviles:2025}. In simulated clouds, steep profiles collapse to form massive, bound clusters, while flatter profiles tend toward distributed fragmentation with longer free-fall times and lower-mass subclusters \citep{Miyama:1987, Girichidis:2011, Chen:2021}. 

Testing these theoretical expectations requires establishing the characteristic density profile over a large and diverse population of molecular clouds, and comparing such structure to signatures of recent star formation. Current observations, however, are largely confined to relatively small samples of nearby cores and clumps on $\sim0.1$--1~pc scales in the Milky Way. These data show that density profiles broadly follow $\alpha\approx1.5$--2 \citep[see review by][]{Beuther:2025}. However, their behavior at larger radii above the core remains contested across different samples \citep[e.g.,][]{Pirogov:2009,Kauffmann:2010,Peretto:2023,Beuther:2024}. Profiles at all scales may also evolve over time, steepening as gas initially collapses \citep{Beuther:2002, Butler:2012, Caldwell:2018, Li:2022} before feedback disrupts the gas and reduces its central concentration \citep{Chevance:2020, Chen:2021, Gieser:2023}. 

Extragalactic surveys such as PHANGS-ALMA \citep{Leroy:2021a} can mitigate the distance uncertainties and modest sample sizes that hinder our view in the Milky Way. By stacking the CO emission of $\sim9\,000$ clouds, \citet{He:2026} recover a two-component radial profile at 150~pc resolution, which traces the clustering of clouds. At the few-parsec scales where individual star-forming regions assemble, a corresponding statistical analysis of cloud structure in a metal-rich target has not been attempted beyond the Milky Way. 

In this paper, we conduct the first systematic extragalactic measurements of resolved cloud density profiles with associated star formation tracers, extending the local view of molecular gas peak structure to a new spatial and statistical regime. To do so, we target NGC~253, the nearest massive, actively star-forming galaxy accessible to ALMA \citep[$D = 3.5\pm0.2$~Mpc,][]{Okamoto:2024}. With a molecule-rich disk environment comparable in stellar mass, morphology, and star formation rate to the Milky Way \citep{Leroy:2021b, McClain:2026}, NGC~253 is an ideal laboratory to study molecular gas structure and the star formation cycle from an external perspective and place local results in their broader context. We combine 7~pc resolution ALMA \twcoto\ observations over a $1.4\times5.6~\mathrm{kpc}$ field \citep[][hereafter \citetalias{Oakes:2025}]{Oakes:2025} with spatially matched VLT/MUSE \ha\ \citep{Congiu:2025} and JWST/MIRI 21~\micron\ (McClain et al., in prep.) imaging (\S\ref{sec:data}). We identify 215 CO peaks and measure their radial structure and physical properties (\S\ref{sec:methods}), then stack them to characterize the typical profile shape and test its dependence on local star formation (\S\ref{sec:results}).

\section{Data: a multiwavelength zoom into NGC~253}
\label{sec:data}

\begin{figure*}[ht]
    \centering
    \includegraphics[width=1.0\linewidth]{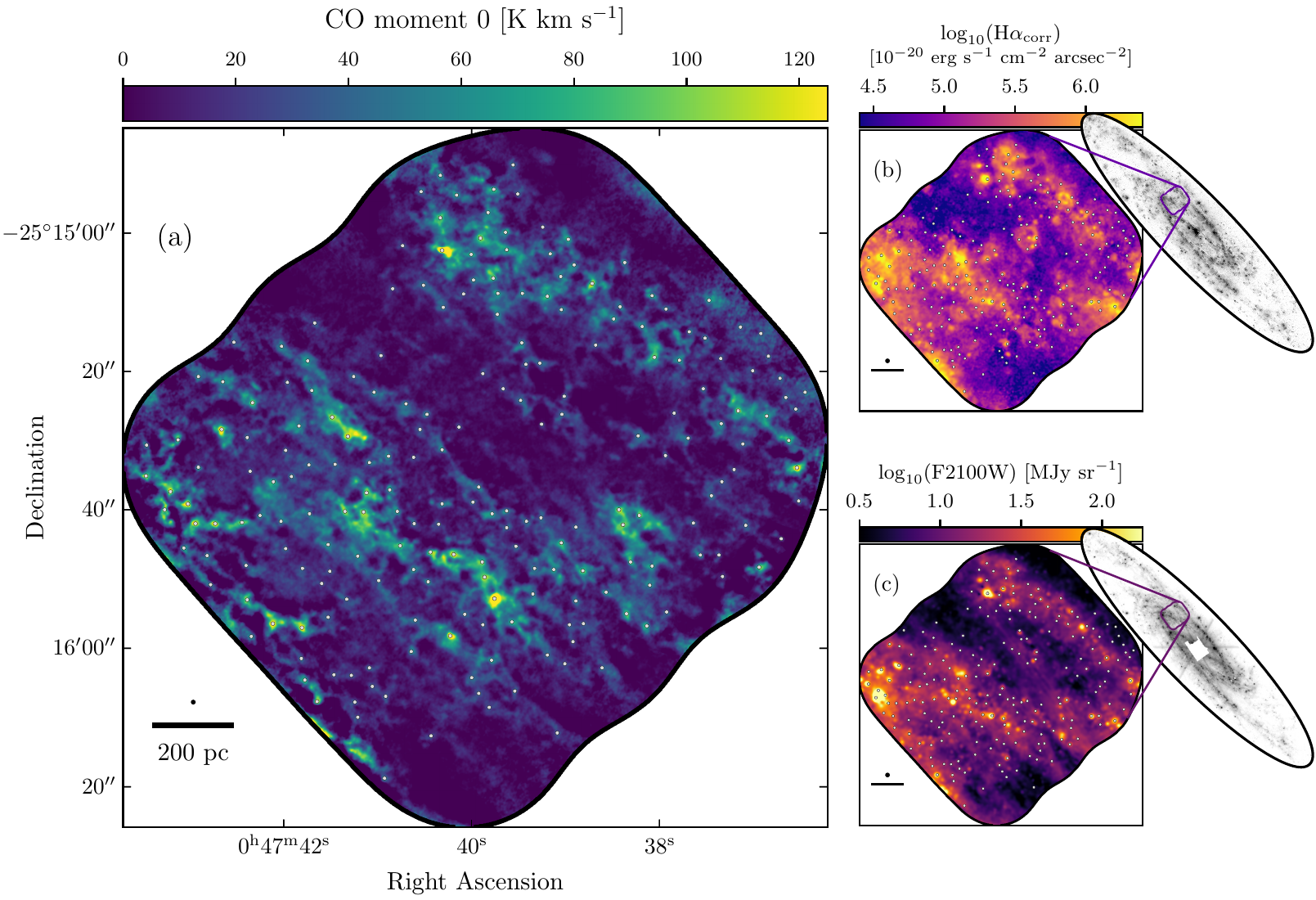}
    \caption{A multiwavelength view of our field in NGC~253, showing (a) ALMA \twcoto\ integrated intensity (moment 0), (b) MUSE extinction-corrected \ha, and (c) JWST F2100W surface brightness. Panels (b) and (c) also show full-disk maps of the same tracer. The 215 CO peaks used in this work are highlighted as gray points. A 200~pc scale bar, along with the FWHM resolution, is indicated in each panel. 
    }
    \label{fig:field}
\end{figure*}

We analyze the high-resolution ($\theta_\mathrm{beam}=0\farcs42\approx7.2~\mathrm{pc}$) ALMA \twcoto\ observations of molecular gas in NGC~253 (PI: E. Rosolowsky) presented by \citetalias{Oakes:2025} (Fig.~\ref{fig:field}a). The observations cover a $1.4\times5.6~\mathrm{kpc}$ (deprojected) field $\sim2$--5~kpc from the galaxy's center, chosen as a representative region in the star-forming disk spanning spiral arms. They combine 12~m, 7~m, and total power data to recover emission on all spatial scales. The typical $1\,\sigma_\mathrm{rms}$ noise of 450~mK per $1~\mathrm{km~s^{-1}}$ channel corresponds to mass surface density and point-mass sensitivities of $5.9~\mathrm{M_\odot~pc^{-2}}$ and 340~\msun\ within the circularized beam.\footnote{Assuming $D=3.5$~Mpc with a field-calibrated $\alpha_\mathrm{CO}^{(1-0)} = 3.68~\mathrm{M_\odot~(pc^2~K~km~s^{-1})^{-1}}$ and $R_{21} = 0.615$ (equivalently $\alpha_\mathrm{CO}^{(2-1)} = 5.99~\mathrm{M_\odot~(pc^2~K~km~s^{-1})^{-1}}$), per \citetalias{Oakes:2025}'s Appendix B.} These spatial and mass scales indicate that we are probing the substructure of individual clouds and approaching the scales of large clumps within them \citep{Ballesteros-Paredes:2020}. Besides the emission cube itself, we also use the associated high-completeness ``broad'' signal mask, the strictly masked intensity-weighted mean velocity (moment 1) map, and RMS noise cube (\citealp{Leroy:2021a}; \citetalias{Oakes:2025}). We base our primary analysis on \twco\ because its higher signal-to-noise ratio lets us trace individual structures to large radii, and use matched \thcoto\ observations from the same program to test the effects of opacity (Appendix~\ref{app:isotopologue}). These data, including processed cubes, masks, and moments for \twco\ and \thco, are now available via the Canadian Advanced Network for Astronomical Research.\footnote{\href{https://www.canfar.net/storage/vault/list/phangs/RELEASES/Oakes_etal_2025}{https://www.canfar.net/storage/vault/list/phangs/RELEASES/ Oakes\_etal\_2025}}

To trace recent star formation activity, we use an extinction-corrected\footnote{Corrected using the \citet{ODonnell:1994} extinction curve assuming an intrinsic $\mathrm{H\alpha/H\beta}$ ratio of 2.86 and $R_\mathrm{V}=3.1$.} \ha\ map from the VLT/MUSE survey of NGC~253 \citep[Fig.~\ref{fig:field}b;][]{Congiu:2025}. We adopt the Gaussian-fit \ha\ flux maps from the PHANGS-MUSE data analysis pipeline \citep{Emsellem:2022}. After convolving with a $0\farcs6$ kernel to increase the signal-to-noise ratio, the mean spatial resolution is $1\farcs0\approx17$~pc. Over the region of our ALMA field, the MUSE \ha\ intensity map has a median $1\,\sigma$ uncertainty of $2.6\times10^{-18}~\mathrm{erg~s^{-1}~cm^{-2}~arcsec^{-2}}$, corresponding to a point-source sensitivity limit of $4.3\times10^{33}~\mathrm{erg~s^{-1}}$ at the distance of NGC~253. 

To capture the 21~\micron\ emission from stochastically heated small dust grains associated with young star-forming regions, we use JWST/MIRI F2100W imaging (Fig.~\ref{fig:field}c; McClain et al., in prep.). These data were obtained as part of Cycle 2 program GO \#2987 (PI: A. Leroy) and reduced using the PHANGS-JWST pipeline \citep{Lee:2023, Williams:2024}. After convolving to match the mean $1\farcs0$ resolution of the MUSE map, the data achieve a median $1\,\sigma$ noise level of $0.08~\mathrm{MJy~sr^{-1}}$ over our field. 

\section{Methods: peaks and profiles} 
\label{sec:methods}

\subsection{Building a spectrally masked peak catalog}
\label{subsec:catalog}

\begin{figure*}[ht]
    \centering
    \includegraphics[width=0.75\linewidth]{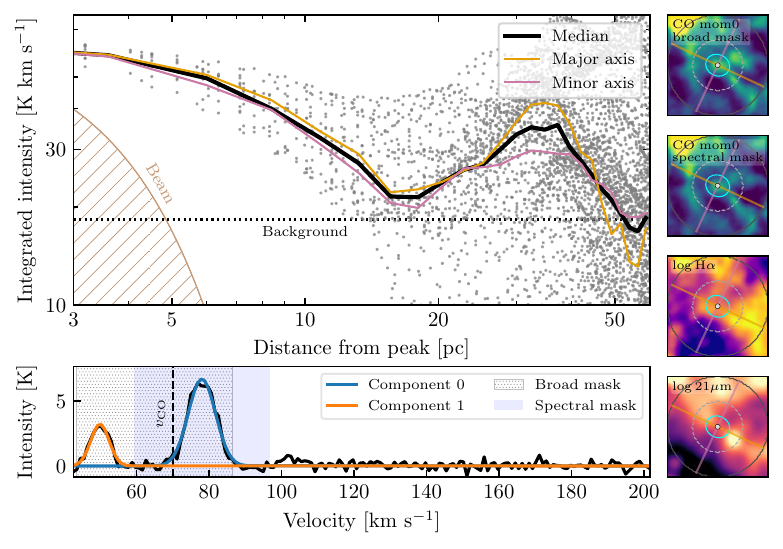}
    \caption{\textbf{Main panel:} Radial \twco\ intensity profile for peak 31. Individual pixels of the masked moment 0 map are shown as gray points, with the azimuthally averaged median profile in black. 
    \textbf{Bottom panel:} The mean CO spectrum within $r<3.6$~pc of the peak (black), in this case decomposed into two significant Gaussian components. Using the peak's characteristic velocity (vertical dashed line), we select a primary component and generate a spectral mask (blue) based on its width (\S\ref{subsec:catalog}). 
    \textbf{Postage stamps:} Cutouts around the peak, as labeled. The maximum radial range of 60~pc (gray) and 30~pc (white, dashed) are indicated, along with the major and minor axes of the second-moment ellipse (cyan, \S\ref{subsec:profiles}). 
    }
    \label{fig:combined_fit_spectrum}
\end{figure*}

We generate a catalog of bright, well-separated CO peaks from the broadly masked integrated intensity (moment 0) map. We identify local maxima via \texttt{scipy.ndimage.maximum\_filter} with a circular search kernel of radius 30~pc, retaining only those brighter than $30~\mathrm{K~km~s^{-1}}\approx180~\mathrm{M_\odot~pc^{-2}}$ ($12\,\sigma_\mathrm{mom0}$, where $\sigma_\mathrm{mom0}=2.5~\mathrm{K~km~s^{-1}}$ is the median uncertainty of the masked maps) and farther than $4\,\theta_\mathrm{beam} \approx 29~\mathrm{pc}$ from the image edge. These thresholds select prominent, independent features over extended or low-contrast emission, yielding 215 spatially distinct peaks (Fig.~\ref{fig:field}, Appendix~\ref{app:catalog}). They encompass the bulk of the molecular emission, as 50\% of the total CO flux lies within 30~pc of a cataloged peak, and 88\% within 60~pc. 

NGC~253's high inclination \citep[$i=76^\circ$,][explored further in Appendix~\ref{app:inclination}]{McCormick:2013} makes the moment 0 map susceptible to line-of-sight contamination. To account for this, we identify and isolate the ``primary'' velocity component of emission toward each peak. We extract the mean spectrum within a circular aperture of radius $\theta_\mathrm{beam}/2\approx 3.6$~pc and decompose it into Gaussian velocity components (Fig.~\ref{fig:combined_fit_spectrum}, bottom)
with the derivative-spectroscopy fitter in \texttt{scousepy} \citep{Henshaw:2016, Henshaw:2019}.\footnote{This implementation wraps the \texttt{pyspeckit} toolkit \citep{Ginsburg:2011, Ginsburg:2022}.} Its default smoothing kernel ($\alpha_\mathrm{fit}=3$ channels) and detection threshold (SNR~$=3$) are adequate for most spectra. For 28\% (61/215), we vary these parameters to better capture the spectral structure, raising $\alpha_\mathrm{fit}$ where the defaults split a single broad line into several narrow components, or lowering the SNR to recover a faint but visible component. Fitting all spectra with default values instead shifts the stacked-profile fits of Table~\ref{tab:profile_fits} by $<0.5\sigma$, and correlations remain consistent with Table~\ref{tab:correlations}. The specific parameters for each peak are given in Appendix~\ref{app:catalog}.

For the 96/215 spectra with multiple significant velocity components, we designate a primary component whose centroid velocity lies closest to $v_\mathrm{CO}$, the median of the strictly masked CO moment 1 map within the aperture. As the moment 1 map is intensity-weighted, this generally selects the brightest component. To guard against blended components, we accept the closest component $i$ only if it is clearly closer to $v_\mathrm{CO}$ than the next-closest component $j$, $|\frac{v_i-v_\mathrm{CO}}{v_j-v_\mathrm{CO}}|<0.8$, and spectrally resolved from it, $|v_i-v_j| > 3\sqrt{\sigma_{v,i}^2+\sigma_{v,j}^2}$, where $v$ and $\sigma_v$ are each component's centroid and Gaussian width. Otherwise, the two components are similarly consistent with $v_\mathrm{CO}$, so we merge them into a combined component with  $\overline{v}=(v_i+v_j)/2$ and $\sigma_v=\max\left(|v_i-v_j|/4,~\sigma_{v,i},~\sigma_{v,j}\right)$. Multi-component incidence is uncorrelated with either star formation tracer and our results are insensitive to ratio thresholds of 0.5--0.9, so these choices do not bias the trends in \S\ref{subsec:sf_trends}. 

Emission outside the resulting window, including other components along the line of sight, is excluded from all subsequent analysis: we integrate the cube within the broad emission mask over $\pm5\sigma_v$ about this centroid and produce a separate spectrally filtered moment 0 map for each peak (Fig.~\ref{fig:combined_fit_spectrum}). Within 30~pc, multi-component peaks retain a median 95\% of the broad-mask CO flux with a 16--84 percentile range of 75--100\%. 

\subsection{Aspect ratios and radial profiles}
\label{subsec:profiles}

With spectrally filtered moment 0 maps in hand, we estimate each peak's background to be a $2\sigma$-clipped median over the annulus $30<r/\mathrm{pc}\leq 60$.\footnote{This threshold yields more consistently convergent backgrounds than percentile or absolute thresholds; Appendix~\ref{app:uncertainties} shows that alternative background prescriptions leave our qualitative results unchanged.} We then characterize each peak's position angle and elongation from the deconvolved, intensity-weighted spatial second moments of its background-subtracted emission, following the \texttt{CPROPS} implementation of \citet{Rosolowsky:2006} (ellipses in Fig.~\ref{fig:combined_fit_spectrum}). 

Finally, we construct azimuthally averaged radial intensity profiles in uniform bins of width $\theta_\mathrm{beam}/3 \approx 2.4~\mathrm{pc}$, recording percentiles of intensity in each bin. We use the median azimuthal profile throughout since it best suppresses contamination from sources unassociated with the peak. The main panel of Fig.~\ref{fig:combined_fit_spectrum} features a representative profile decomposed along the full azimuth as well as along major- and minor-axis quadrants, each averaging emission within $45^\circ$ of the corresponding axis. 

\section{Results: unpacking the peak population}
\label{sec:results}

\subsection{Overview of the CO peaks}
\label{subsec:overview}

The 215 CO peaks (\S\ref{subsec:catalog}) follow the two spiral arms crossing our field of view (Fig.~\ref{fig:field}), with a typical projected nearest-neighbor separation of $55^{+17}_{-13}$~pc.\footnote{Throughout, statistics are quoted as the median with super/subscripts giving the 16th and 84th percentiles of the sample distribution, unless otherwise noted.} Because this separation is smaller than our 60~pc profile extent, neighboring apertures may overlap at large radii; a watershed test in \S\ref{subsec:geometries} demonstrates that our qualitative results are unaffected. 

Peaks span central intensities of $43^{+35}_{-18}~\mathrm{K~km~s^{-1}}$ above local sigma-clipped backgrounds of $8^{+12}_{-5}~\mathrm{K~km~s^{-1}}$ (\S\ref{subsec:profiles}). Within 30~pc, they have luminosities of $\left(3^{+4}_{-2}\right)\times10^4~\mathrm{K~km~s^{-1}~pc^2}$, corresponding to total molecular gas masses of $\left(1.9^{+2.5}_{-1.4}\right)\times10^5$~\msun. The associated spectral components have Gaussian FWHM of $11^{+6}_{-4}~\mathrm{km~s^{-1}}$ (\S\ref{subsec:catalog}). Beam-convolved Gaussian fits to individual peaks give a characteristic size FWHM of $21^{+14}_{-8}$~pc, though we note that the profiles are not intrinsically Gaussian (\S\ref{subsec:geometries}). These properties --- masses of $\sim10^5$~\msun, velocity line widths of a few $\mathrm{km~s^{-1}}$, and sizes of $\sim20$~pc --- appear comparable to well-studied Galactic clouds such as the Orion complexes \citep{Bally:2008, Heyer:2015} and sit near the middle of the multiscale \citetalias{Oakes:2025} hierarchy in the same field. The distributions are presented in Appendix~\ref{app:catalog}. At the 1--10\% efficiencies typical of cloud-scale star formation \citep{Chevance:2023}, we are in the regime of stochastically sampled associations rather than massive clusters \citep{Ashworth:2017}. 

\subsection{Geometries of stacked profiles}
\label{subsec:geometries}

\begin{figure*}[ht]
    \centering
    \includegraphics[width=1.0\linewidth]{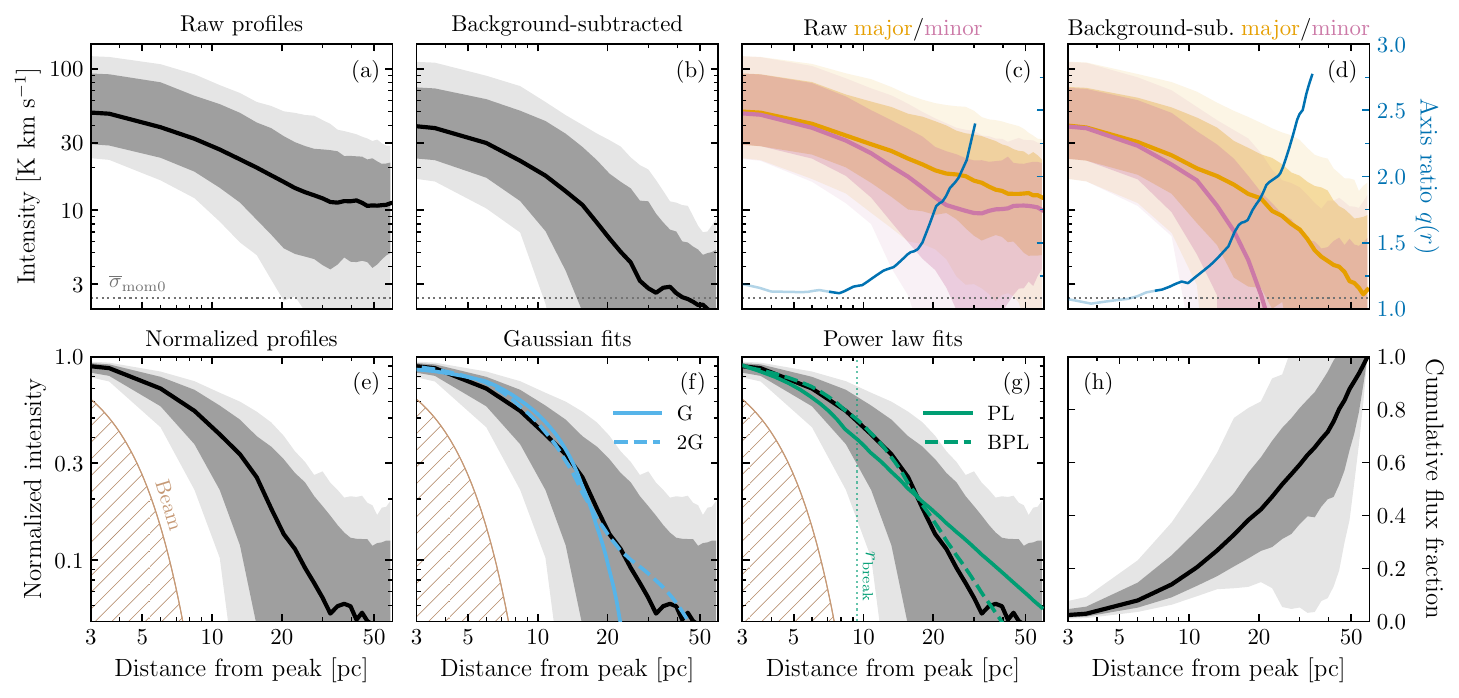}
    \caption{Stacked radial profiles of the CO peak sample. In each panel, thick lines show the sample median and the shaded bands enclose the 16--84\% and 5--95\% ranges. The hatched region shows the beam profile with $\theta_\mathrm{FWHM}\approx7.2$~pc, normalized to unity at $r=0$. \textit{Top row:} median profiles before (a) and after (b) background subtraction, and the corresponding major- and minor-axis profiles of the raw (c) and background-subtracted (d) data (\S\ref{subsec:profiles}). Panels (c) and (d) also include the implied axis ratio $q(r)$ in dark blue. The median integrated $\sigma_\mathrm{mom0}$ is shown as a dotted line. \textit{Bottom row:} the background-subtracted, peak-normalized median profile (e), with the beam-convolved G and 2G (f) and PL and BPL (g) fits of Table~\ref{tab:profile_fits}; the dotted line in (g) marks the best-fit BPL break radius. In panel (h) we show the corresponding cumulative flux fraction within 60~pc. 
    }
    \label{fig:stacked_profiles}
\end{figure*}

We stack all 215 radial intensity profiles in Fig.~\ref{fig:stacked_profiles}, averaging over non-axisymmetric structure and local fluctuations to reveal the characteristic geometry. Panel (a) shows the raw stacked profiles. In panel (b) we subtract a local background from each peak (\S\ref{subsec:profiles}) to isolate it against more diffuse emission and to enable comparisons across the map. The median background of $8~\mathrm{K~km~s^{-1}}$ closely matches the median intensity measured at $>30$~pc from every peak and so is representative of the typical inter-peak gas. Profiles reach this background at 20--60~pc, with emission unrelated to the central peak driving increased scatter beyond $r\approx30$~pc.

\subsubsection{An elongated, two-component form}
Panels (c) and (d) of Fig.~\ref{fig:stacked_profiles} decompose the profiles along each peak's major and minor axes (defined in \S\ref{subsec:profiles}). The ratio of radii at which they reach a given intensity level gives the isophotal axis ratio $q(r)$. At small radii, the circular beam drives $q$ toward unity and we observe a round inner structure ($q=1.15^{+0.04}_{-0.04}$ at 7~pc).\footnote{Uncertainties follow a bootstrap over the peak sample, resampling with replacement.} Farther out, however, peaks become increasingly elongated, reaching $q=1.8^{+0.1}_{-0.1}$ at 20~pc and $2.4^{+0.1}_{-0.2}$ at 30~pc. Beyond this point, the minor-axis profiles reach background and $q$ is not well-defined. The same trend is present before background subtraction, pointing to substantial filamentary structure on 20--60~pc scales (also evident in Fig.~\ref{fig:field}). The median two-dimensional stack shows that this structure is partially disk-aligned (Appendix~\ref{app:inclination}), consistent with in-plane projection or a preferential filamentary axis. 

In panel (e) we normalize each background-subtracted profile to its central (peak) intensity. This further homogenizes the profile shapes, although significant scatter remains above the beam scale, which we find to be partly systematic at the population level (\S\ref{subsec:sf_trends}). The corresponding cumulative distributions (panel h) show that the median profile encloses half its total 60~pc flux within $\sim20$~pc.

Core populations at parsec scales and below are commonly described by a single analytic form \citep[e.g.,][]{Beuther:2025}. To test whether the profiles in NGC~253 follow such a form, we fit four models to the background-subtracted, peak-normalized median profile within $r<60$~pc: a single (G) and double (2G) Gaussian, as
\begin{equation}
    \label{eq:gaussian}
    I(r) = I_\mathrm{G}~e^{-r^2/(2\sigma^2_\mathrm{G})}
\end{equation}
\begin{equation}
    \label{eq:gaussian_two}
    I(r) = I_\mathrm{G,1}~e^{-r^2/(2\sigma^2_\mathrm{G,1})} + I_\mathrm{G,2}~e^{-r^2/(2\sigma^2_\mathrm{G,2})}
\end{equation}
and a single (PL) and broken (BPL) power law, as
\begin{equation}
    \label{eq:powerlaw}
    I(r) = I_\mathrm{p}~\left(r/r_\mathrm{c}\right)^{-\gamma}
\end{equation}
\begin{equation}
    \label{eq:powerlaw_two}
    I(r) =
    \begin{cases}
        I_\mathrm{p}~\left(r/r_\mathrm{c}\right)^{-\gamma_\mathrm{in}}, & r \le r_\mathrm{break} \\
        I_\mathrm{p}~\left(r_\mathrm{break}/r_\mathrm{c}\right)^{-\gamma_\mathrm{in}}\left(r/r_\mathrm{break}\right)^{-\gamma_\mathrm{out}}, & r > r_\mathrm{break}
    \end{cases}
\end{equation}
where $r_\mathrm{c}=10$~pc is a fixed normalization radius. Each model is evaluated on the pixel grid of the data, convolved with the two-dimensional synthesized beam, and averaged in the same radial bins as the observed profile before fitting.\footnote{We fit by unweighted least-squares minimization with \texttt{scipy.optimize.curve\_fit} \citep{scipy:2020}.} Panels (f) and (g) compare the data to these analytic fits.

\begin{deluxetable*}{llccccc}
    \tablecaption{Functional fits to the median stacked radial profile\label{tab:profile_fits}}
    \tablewidth{0pt}
    \tablehead{
      \colhead{Model} & \colhead{Parameter} & \colhead{Value $\pm$ stat.} &
      \colhead{Sys.\ range} & \colhead{Bias} & \colhead{BIC} & \colhead{RMS}
    }
    \startdata
        Gaussian (G; Eq.~\ref{eq:gaussian})
          & $I_\mathrm{G}$ & $1.04^{+0.02}_{-0.01}$ & $0.86$--$1.09$ & $+0.001$ & $-140$ & $0.053$ \\
          & $\sigma_\mathrm{G}$ & $8.9^{+0.3}_{-0.4}$ & $7.8$--$9.3$ & $+0.02$ & & \\[2pt]
        Double Gaussian (2G; Eq.~\ref{eq:gaussian_two})
          & $I_\mathrm{G,1}$ & $1.01^{+0.03}_{-0.02}$ & $0.69$--$1.02$ & $+0.002$ & $-184$ & $0.020$ \\
          & $I_\mathrm{G,2}$ & $0.13^{+0.03}_{-0.02}$ & $0.13$--$0.56$ & $+0.001$ & & \\
          & $\sigma_\mathrm{G,1}$ & $6.9^{+0.2}_{-0.4}$ & $4.0$--$6.9$ & $-0.05$ & & \\
          & $\sigma_\mathrm{G,2}$ & $32^{+4}_{-3}$ & $11$--$32$ & $-0.08$ & & \\[2pt]
        Power law (PL; Eq.~\ref{eq:powerlaw})
          & $I_\mathrm{p}$ & $0.35^{+0.01}_{-0.01}$ & $0.29$--$0.48$ & $+0.001$ & $-145$ & $0.048$ \\
          & $\gamma$ & $1.00^{+0.02}_{-0.02}$ & $0.68$--$1.15$ & $-0.001$ & & \\[2pt]
        Broken power law (BPL; Eq.~\ref{eq:powerlaw_two})
          & $I_\mathrm{p}$ & $0.52^{+0.02}_{-0.02}$ & $0.41$--$0.54$ & $+0.01$ & $-208$ & $0.012$ \\
          & $\gamma_\mathrm{in}$ & $0.65^{+0.02}_{-0.05}$ & $0.60$--$0.78$ & $-0.01$ & & \\
          & $\gamma_\mathrm{out}$ & $1.65^{+0.05}_{-0.10}$ & $1.43$--$3.14$ & $-0.02$ & & \\
          & $r_\mathrm{break}$ & $9.3^{+0.6}_{-1.2}$ & $8.3$--$12.5$ & $-0.2$ & & \\
    \hline
        \multicolumn{2}{l}{$\Delta\mathrm{BIC}$ (PL $-$ BPL)} & $63^{+9}_{-11}$ & $56$--$83$ & & & \\
        \multicolumn{2}{l}{$\Delta\mathrm{BIC}$ (G $-$ 2G)} & $44^{+8}_{-5}$ & $40$--$61$ & & & \\
        \multicolumn{2}{l}{$\Delta\mathrm{BIC}$ (2G $-$ BPL)} & $24^{+6}_{-10}$ & $-21$--$\,+40$ & & & \\
    \enddata
    \tablecomments{Fits to the background-subtracted, peak-normalized median stacked profile; models are convolved with the synthesized beam ($\theta_\mathrm{beam}\approx7$~pc) before comparison. Statistical uncertainties are the 16--84\% range of 1000 bootstrap resamples of the stack, the systematic range spans six plausible methodological variants of the pipeline, and bias is the median parameter offset recovered from a fiducial model injection test (Appendix~\ref{app:uncertainties}). Lower BIC and RMS point to a better fit; positive $\Delta\mathrm{BIC}$ strongly favors the two-component models and favors a broken power law over the double Gaussian. 
    }
\end{deluxetable*}

Table~\ref{tab:profile_fits} lists the fit parameters, with goodness of fit quantified by the Bayesian information criterion \citep[BIC;][]{Schwarz:1978} and the model$-$data RMS deviation. Within each family, adding a second component to the fit is decisively preferred ($\Delta\mathrm{BIC}>40$, $\Delta\mathrm{RMS}>60\%$). Because the BIC already penalizes additional parameters, this suggests a real transition in the profile shape. 

The profile is therefore not a monolithic structure with a single slope or width (see the robustness tests below and in Appendix~\ref{app:uncertainties}). The outer envelope must be modeled separately from the central peak, echoing the two-component structure found by \citet{He:2026} for CO structures at 150~pc scales and the \hii\ region morphology described by \citet{McClain:2026} in this galaxy. The broken power law is formally preferred over the double Gaussian, but $\Delta\mathrm{BIC}$'s systematic range spans zero (Table~\ref{tab:profile_fits}) so the underlying functional form is not strongly constrained. Both unresolved substructure and \twco\ opacity (Appendix~\ref{app:isotopologue}) can flatten the inner profile, so $r_\mathrm{break}$, which lies near the beam scale, is only loosely constrained and is best read as an upper limit on the transition radius. Were the break primarily set by the beam, however, individually fit peaks would cluster near $\theta_\mathrm{beam}$ rather than spanning 8--28~pc as we observe below. 

\subsubsection{Core-like inner profiles with a steep fall-off}

Assuming a spherical distribution whose integrated intensity traces the column density,\footnote{\twco\ is optically thick in these peaks and more strongly saturated at their centers, which flattens the inner profile. Beam-matched \thco\ is steeper inside the break by $\Delta\gamma_\mathrm{in}=\gamma_\mathrm{in,13}-\gamma_\mathrm{in,12}=+0.32^{+0.16}_{-0.15}$, so $\alpha_\mathrm{in}$ below is an underestimate; the true column-density slope likely lies between 1.65 and 2 (Appendix~\ref{app:isotopologue}).} an inverse Abel transform converts the projected profile of Eq.~\ref{eq:powerlaw_two} into a three-dimensional density profile with $\rho \propto r^{-\alpha} = r^{-(\gamma+1)}$ in each regime and a transition near $r\approx r_\mathrm{break}$. For our data, this implies $\alpha_\mathrm{in} = 1.65^{+0.02}_{-0.05}$ and $\alpha_\mathrm{out} = 2.65^{+0.05}_{-0.10}$. The double Gaussian deprojects to two three-dimensional Gaussians of unchanged widths; here, a compact $\sigma_\mathrm{G,1}\approx7$~pc central component embedded in a $\sigma_\mathrm{G,2}\approx32$~pc envelope.

The inner power-law slope falls within the $\alpha\approx1.5$--2 predicted for systems dominated by scale-free gravitational collapse \citep[e.g.,][]{Girichidis:2014, Li:2018, Vazquez-Semadeni:2019}, extending Milky Way observations of this behavior to $\sim10$~pc structures. For a spherical power law, it corresponds to a density PDF tail of slope $3/\alpha_\mathrm{in}\approx1.5$--1.8, consistent with resolved observations of local clouds \citep{Kainulainen:2014} and within the range \citet{Meidt:2025} require to match star formation efficiencies in PHANGS galaxies. Density profiles this steep also imply more centrally concentrated clouds than the uniform geometry often assumed for extragalactic virial analyses \citep{Bertoldi:1992}.\footnote{For example, the geometric correction factor for the virial mass, $f = \frac{1-\alpha/3}{1-2\alpha/5}$, increases from $\alpha=1$ to $\alpha=2$ by a factor of 1.5 \citep{Bertoldi:1992}.}

The steep outer profile is less expected. Galactic profiles more often flatten outward from core to clump scales \citep{Beuther:2024, Beuther:2025} with parent cloud profiles that are shallower than those of the clumps embedded within them \citep{Peretto:2023}. Much of the steepening we observe reflects the elongated shape of the peaks rather than a spherically symmetric decline. At large radii the median falls to background, so an azimuthally averaged profile is truncated by its minor-axis extent. Fitting to the axis-aligned profiles (Fig.~\ref{fig:stacked_profiles}d) makes this explicit: $\gamma_\mathrm{out,maj}=1.34^{+0.16}_{-0.14}$ against $\gamma_\mathrm{out,min}=3.3^{+0.6}_{-0.5}$, so the profile along each ridge is far shallower than the profile across it. Our background subtraction strongly suppresses the minor axis by lowering its intensity so that $\gamma_\mathrm{out,min}$ may be best read as an upper bound; nonetheless, the elongation persists without it (Fig.~\ref{fig:stacked_profiles}c; Appendix~\ref{app:inclination}). This steep-edged cross-section resembles the radial profiles of Galactic filaments across a range of scales \citep[e.g.,][]{Arzoumanian:2011, Zucker:2018}. Even so, a milder steepening (with $\Delta\gamma\approx0.7$) remains along the major axis alone and suggests that non-spherical geometry is not the full explanation. 

Although the exact value of $\gamma_\mathrm{out}$ depends on the background treatment, the two-component form with a steep outer profile is not an observational or methodological artifact. In Appendix~\ref{app:uncertainties}, we show that it holds in 100\% of bootstrap resamples, across all six methodological variants (including without background subtraction), and in every injected realization. The break also persists and even becomes more prominent in optically thinner \thco\ (Appendix~\ref{app:isotopologue}), although \twco\ opacity causes us to underestimate $\gamma_\mathrm{in}$. Sensitivity is not a limiting factor, as the noise floor $\sigma_\mathrm{mom0}$ lies well below the outer profile (Fig.~\ref{fig:stacked_profiles}). Nor does blending with neighboring structures create the break: a watershed segmentation assigning each pixel to a single peak \citep{vanderWalt:2014} removes most emission beyond 30~pc, steepening $\gamma_\mathrm{out}$ to 2.2 and moving $r_\mathrm{break}$ to 13~pc with $\gamma_\mathrm{in}$ nearly unchanged. In fact, emission at large radii does not drive the steepening, as refitting within $r<30$~pc returns a \textit{steeper} $\gamma_\mathrm{out} = 2.0^{+0.1}_{-0.3}$ at $r_\mathrm{break}=11.1^{+0.5}_{-1.5}$~pc. Finally, our result is not an artifact of stacking. Fit individually, $78\%$ of peaks prefer a broken over a single power law, with $\gamma_\mathrm{in}=0.7^{+0.6}_{-0.3}$ and $\gamma_\mathrm{out}=2.0^{+3.0}_{-1.9}$ at $r_\mathrm{break}=15^{+13}_{-7}$~pc. 

We briefly consider two physical effects that may also shape the edge. First, CO can be photodissociated in the diffuse outskirts of clouds. At 20--30~pc, raw profile intensities (before background subtraction) of $\sim10~\mathrm{K~km~s^{-1}}$ imply $N(\mathrm{H_2})\approx3\times10^{21}~\mathrm{cm}^{-2}$, within a factor of a few of where CO-dark layers may develop \citep{Wolfire:2010}. Second, the edge could mark where self-gravity gives way to an envelope coupled to the galactic potential \citep{Meidt:2018, Meidt:2020, Meidt:2025} or bounded by the surrounding turbulent medium \citep{Field:2011}. Indeed, the peaks' internal turbulent pressure, $P_\mathrm{int}/k_\mathrm{B}\sim \rho\sigma_v^2/k_\mathrm{B}\sim10^5~\mathrm{K~cm^{-3}}$, is comparable to the dynamical equilibrium pressure across our field, $P_\mathrm{DE}/k_\mathrm{B}\approx1$--$3\times10^5~\mathrm{K~cm^{-3}}$ \citep{Sun:2020, Sun:2022}. Under galactic forcing, isothermal gas should settle into an envelope of width $\sigma_v/\kappa$ \citep{Meidt:2025}; our median $\sigma_v\approx4.5~\mathrm{km~s^{-1}}$ and $\kappa\approx\sqrt{2}V_\mathrm{c}/R\approx100~\mathrm{km~s^{-1}~kpc^{-1}}$ \citep{Hlavacek-Larrondo:2011} predict 45~pc, comparable to the $\sigma_\mathrm{G,2}\approx32$~pc envelope of the double Gaussian fit. Local variations in $\sigma_v$ and $\kappa$ would naturally produce a (possibly environmentally mediated) range of break radii instead of a universal characteristic scale, as we observe and as \citetalias{Oakes:2025} found for bound structures in this same field. 

\subsection{The relation between profile shape and local star formation}
\label{subsec:sf_trends}

\begin{figure*}[ht]
    \centering
    \includegraphics[width=0.9\linewidth]{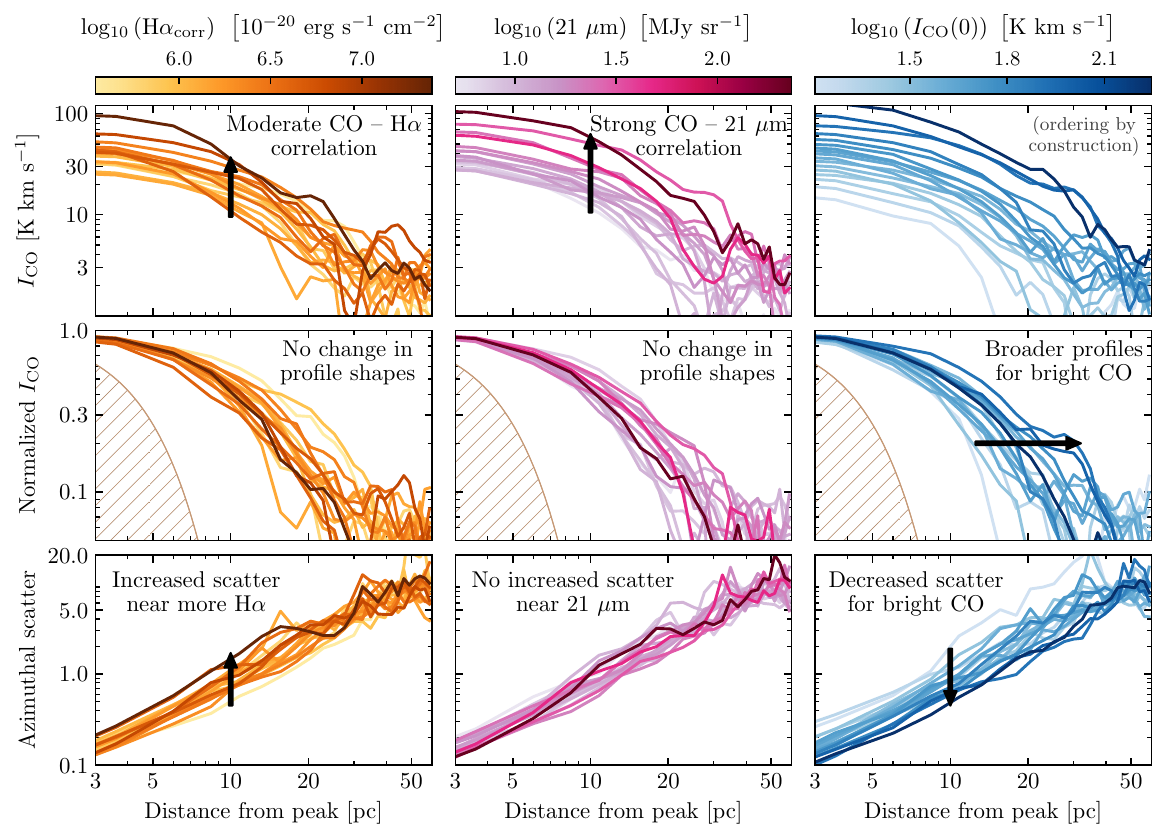}
    \caption{
        Binned CO(2--1) radial profiles around the peaks. The left and center columns bin profiles by star formation tracer (\ha\ flux or JWST 21~\micron\ surface brightness) measured within 30~pc of each peak. The right column instead bins by the peaks' own central CO intensity, $I_\mathrm{CO}(0)$. Within each column, peaks are sorted into 17 equal-number percentile bins, with 12 or 13 structures each, and each curve shows the median profile over that bin. Rows show, from top to bottom: the background-subtracted, median azimuthally averaged CO intensity $I_\mathrm{CO}$ (as in Fig.~\ref{fig:stacked_profiles}b); the same profiles normalized to their innermost radial bin (as in Fig.~\ref{fig:stacked_profiles}e); and the azimuthal scatter (Eq.~\ref{eq:scatter}) as a function of radius. The hatched region in the middle row marks the beam FWHM. Association with \ha\ and 21~\micron\ emission, tracing more active star formation, corresponds to brighter CO peaks but similar profile shapes; however, the \ha\ association is accompanied by increased azimuthal scatter, while the 21~\micron\ association is not.
    }
    \label{fig:sf_stacks}
\end{figure*}

We quantify each peak's association with local \ha\ or 21~\micron\ emission by integrating over a 30~pc aperture around the peak. At 1$\arcsec$ resolution, neither tracer resolves the CO peaks themselves, so these measurements characterize the local star-forming environment of each peak. In Fig.~\ref{fig:sf_stacks}, we stack profiles in 17 equal-number bins of star formation tracer brightness (12--13 peaks each) to explore how the profile shape changes. Table~\ref{tab:correlations} quantifies these trends by correlating the tracer measurements with per-peak structure metrics, independent of binning.

\paragraph{Brightness}
Figure~\ref{fig:sf_stacks} and Table~\ref{tab:correlations} clearly demonstrate that CO peaks near \ha\ and 21~\micron\ emission are systematically more luminous, with brighter central intensities and higher inferred masses. The CO--\ha\ correlation is well established at $\gtrsim100$~pc \citep[e.g.,][]{Pessa:2021}, but is expected to weaken at smaller scales as individual regions decorrelate \citep[e.g.,][]{Schruba:2010, Onodera:2010, Kruijssen:2019}. Our measurements show that it persists down to 7--30~pc and to individual CO peaks. The correlation with 21~\micron\ is stronger still, extending to smaller scales the finding that 21~\micron\ emission traces a combination of the gas column and dust heating by recent star formation \citep[e.g.,][]{Leroy:2023, Belfiore:2023}. In Appendix~\ref{app:isotopologue}, we use matched \thco\ imaging to show that the observed brightness enhancement follows real variation in the gas column density. \thco\ tracks both tracers at least as strongly as \twco, and the \thco/\twco\ ratio rises toward star formation, so opacity and abundance effects cause \twco\ to understate the column contrast.

\begin{deluxetable}{llll}
    \tablecaption{Rank correlation between profile structure metrics and star formation tracers.\label{tab:correlations}}
    \tablewidth{0pt}
    \tablehead{
      \colhead{Metric} & \colhead{Tracer} & \colhead{$(\rho_\mathrm{S},~p)_\mathrm{simple}$} & \colhead{$(\rho_\mathrm{S},~p)_\mathrm{partial}$}
    }
    \startdata
        $I_\mathrm{CO}(0)$ & \ha & $+0.40,~<10^{-8}$ & \nodata \\
         & 21~\micron & $+0.61,~<10^{-22}$ & \nodata \\
    \hline
        MCI & \ha & $+0.13,~0.06$ & \nodata \\
         & 21~\micron & $-0.03,~0.64$ & \nodata \\
    \hline
        Scatter & \ha & $+0.17,~0.01$ & $+0.24,~<10^{-3}$ \\
         & 21~\micron & $+0.02,~0.79$ & $+0.11,~0.10$ \\
    \hline
        Asymmetry & \ha & $+0.14,~0.03$ & $+0.27,~<10^{-4}$ \\
         & 21~\micron & $+0.05,~0.51$ & $+0.25,~<10^{-3}$ \\
    \hline
        Elongation & \ha & $+0.17,~0.01$ & $+0.23,~<10^{-3}$ \\
         & 21~\micron & $+0.05,~0.47$ & $+0.14,~0.05$ \\
    \hline
    \enddata
    \tablecomments{Spearman rank correlation coefficients $\rho_\mathrm{S}$ and their corresponding p-values, with partial correlations controlling for central CO brightness. Tracer association is defined by the enclosed flux (\ha) or mean surface brightness (21~\micron) within 30~pc. Metrics are computed within $r<30$~pc, as follows (\S\ref{subsec:sf_trends}): $I_\mathrm{CO}(0)$ --- the background-subtracted peak (central) CO intensity; MCI --- the multiple concentration index \citep{Thilker:2022}, a measure of peak concentration; Scatter --- median normalized azimuthal scatter (Eq.~\ref{eq:scatter}); Asymmetry --- normalized, intensity-weighted mean RMS deviation between four axis-aligned quadrant profiles; Elongation --- the deconvolved second-moment axis ratio (\S\ref{subsec:profiles}). 
    }
\end{deluxetable}

\paragraph{Profile shape and concentration}
Normalized profiles (Fig.~\ref{fig:sf_stacks}, second row) show that this brightness trend is not accompanied by a change in profile shape: median profiles are consistent across all \ha\ and 21~\micron\ bins, with no systematic difference in steepness or width. The absence of a systematic trend is notable because the density profile slope has been treated as an evolutionary indicator for molecular clumps, expected to steepen as gas collapses \citep{Butler:2012,Gomez:2021,Li:2022,Xu:2024} and to flatten again once \hii\ regions fragment and disperse their surroundings \citep{Didelon:2015, Gieser:2023}. These trends are calibrated on $\lesssim1$~pc core and clump scales, but we find that profile steepness carries little predictive information about star formation at 7--30~pc scales. 

Similarly, we find that star-forming and quiescent structures have equivalent concentrations on our scales. We quantify profile concentration across the peak population using the multiple concentration index (MCI) of \citet{Thilker:2022}. The MCI averages several renormalized concentration indices (enclosed-flux ratios $F(r_\mathrm{in})/F(r_\mathrm{out})$) evaluated at $r=[1,2,3,4]\times\theta_\mathrm{beam}$, capturing concentration over a wider radial range than a single index. The MCI rank correlations presented in Table~\ref{tab:correlations} imply that the processes setting the azimuthally averaged radial profile act independently of, or before, stellar feedback having a large effect. 

CO-bright peaks are the exception. The third column of Fig.~\ref{fig:sf_stacks} bins profiles by their central intensity $I_\mathrm{CO}(0)$ and shows that the brightest peaks are systematically broader and fall off more slowly, in agreement with the results of \citet{He:2026} at 150~pc resolution. This broadening is absent in beam-matched \thco\ (Appendix~\ref{app:isotopologue}), so it at least partly reflects stronger \twco\ saturation in the brightest peaks; the remaining trend could reflect a simple intensity-size relation or these peaks' location within extended reservoirs of relatively dense CO-bright gas.

\paragraph{Regularity and disruption}
While local star formation appears to leave the azimuthally averaged profile shape unchanged, it has a significant effect on the scatter about that average. In the bottom row of Fig.~\ref{fig:sf_stacks}, we show the normalized azimuthal scatter, estimated as 
\begin{equation}
\label{eq:scatter}
    (P_{84}-P_{16})/P_{50}
\end{equation}
for percentile $P$ (Fig.~\ref{fig:stacked_profiles}). Within $r<30$~pc, the scatter appears elevated for \ha-bright peaks and suppressed for CO-bright peaks; however, no corresponding trend is visible for 21~\micron. 

To test whether this holds across the peak population, and whether it appears in other measures of azimuthal regularity, we compute three scalar metrics within $r<30$~pc. Each captures a different departure from a smooth, circularly symmetric profile: 
\begin{enumerate}
    \item Scatter: the median of Eq.~\ref{eq:scatter}'s normalized azimuthal scatter; 
    \item Asymmetry: the mean normalized, intensity-weighted RMS deviation between four radial profiles corresponding to quadrants aligned with the position angle estimate of \S\ref{subsec:profiles};\footnote{We prefer this asymmetry metric to the more common index of \citet{Conselice:2003}, which only captures bipolar structure.} 
    \item Elongation: the deconvolved aspect ratio of intensity-weighted second moments of area, estimated in \S\ref{subsec:profiles}. 
\end{enumerate}
The resulting correlations with \ha\ and 21~\micron\ association are reported in Table~\ref{tab:correlations}. Because both tracers correlate significantly with CO intensity, we also compute partial correlations that hold each peak's $I_\mathrm{CO}(0)$ fixed to isolate the morphological signal from brightness. The scatter, asymmetry, and elongation all correlate positively with nearby \ha\ emission, both before and after this control. Individually, the correlations are relatively weak ($\rho\approx0.2$--0.3), but their consistent sign and the dilution expected from noise, projection, and cluster-gas offsets suggest a real if modest effect. For 21~\micron\ emission, only the asymmetry parameter reaches significance ($p<0.05$) and only after the partial control. Together, these three metrics point to a coherent morphological signature of disruption that is clearest for \ha\ emission and only marginal for 21~\micron. In Appendix~\ref{app:isotopologue}, we control for each peak's central \thco/\twco\ ratio to show that opacity effects do not drive this signature, consistent with real differences in the molecular gas distribution.

The \ha--21~\micron\ contrast may reflect different phases and evolutionary stages traced by our star formation proxies. Dust heating and the resulting enhancement in 21~\micron\ emission begin when young clusters are still embedded in their natal gas \citep[e.g.,][]{Hassani:2023, Kim:2023}, while \ha\ emission is only observable once an \hii\ region is relatively exposed \citep[a transition that can occur rapidly in nearby galaxies;][]{Hannon:2022}. Winds and ionization fronts from exposed \hii\ regions inject energy and momentum into the surrounding ISM, dissociating low-intensity gas and restructuring the local cloud \citep[e.g.,][]{Walch:2012, Tremblin:2014, Didelon:2015, Chevance:2023}. Because 21~\micron\ emission arises from dust heated by the ambient radiation field as well as by embedded and exposed young stars, its association with the natal star-forming region, and hence with the disrupted CO phase, may be diluted. If disruption is a hallmark of this exposed phase, scatter, asymmetry, and elongation should rise with \ha\ brightness more closely than with 21~\micron, as we observe. Quiescent, CO-rich structures remain relatively undisturbed, while their star-forming neighbors are restructured by feedback from emerging \hii\ regions. Such disruption need not broaden the azimuthally averaged profile, as young clusters are typically displaced from molecular gas peaks by tens of parsecs \citep[e.g.,][]{Ochsendorf:2016, Grasha:2019}. Profiles centered on surviving CO maxima can therefore register feedback as asymmetry and scatter without a systematic radial broadening. 

\section{Conclusions}
\label{sec:conclusions}

We have measured the radial CO profiles of 215 bright peaks at 7~pc resolution in the disk of NGC~253 and compared them to matched MUSE \ha\ and JWST 21~\micron\ imaging.

\paragraph{Peak structure (\S\ref{subsec:overview} and \S\ref{subsec:geometries})}
After background subtraction, the peaks in our catalog have molecular gas masses of $\sim2\times10^5$~\msun\ within 30~pc, characteristic sizes of $\sim20$~pc, and line widths of a few $\mathrm{km~s^{-1}}$. Their stacked emission is round near the center but becomes highly elongated in the outskirts, reaching an aspect ratio of 2.4 at 30~pc. Beam-convolved fits to the stacked median require two components: a double Gaussian and a broken power law both fit well, while single-component models do not. Deprojected into three dimensions, the inner power-law density slope $\alpha_\mathrm{in}=1.65^{+0.02}_{-0.05}$, underestimated by up to $\sim$0.3 due to \twco\ opacity, matches predictions for self-gravitating collapse and literature measurements of Milky Way cores and clumps at $\lesssim1$~pc. The profile steepens sharply to $\alpha_\mathrm{out}\approx2.7$ beyond a break at $\lesssim10$~pc, whose exact radius varies from peak to peak. Much of this steepening is set by the elongated shape of these filamentary structures, while the remaining contribution may reflect a CO-dark layer or a transition to a new kinematic and pressure regime. 

\paragraph{Relation to star formation (\S\ref{subsec:sf_trends})} 
The presence of nearby \ha\ and 21~\micron\ emission is strongly associated with the CO brightness of individual peaks, showing that these correlations persist to the 30~pc scales that we average over. Notably, the normalized profile shape does not depend on \ha\ or 21~\micron\ brightness, but its regularity does: peaks near bright \ha\ emission show modestly but systematically higher azimuthal scatter, asymmetry, and elongation. For 21~\micron-associated peaks, only asymmetry correlates weakly, and only after controlling for the CO intensity. We tentatively interpret this contrast as an evolutionary sequence. Feedback associated with the formation of young stars disturbs the gas morphology once \hii\ regions are exposed and bright in \ha, while 21~\micron\ emission, coupled to the broader molecular medium over a longer period, dilutes the signal. 

Our results provide the first resolved (7--60~pc) view of molecular cloud density structure with matched star formation tracers in the disk of a galaxy beyond the Local Group and indicate that the clearest imprint of star formation on parsec scales lies not in the steepness of the radial profile but in its regularity. 

\begin{acknowledgments}

We thank the anonymous referee for their thoughtful comments, which strengthened the analysis and presentation of this work.

This work was carried out as part of the PHANGS collaboration.

This paper makes use of the following ALMA data, which have been processed as part of the PHANGS-ALMA CO(2--1) survey: \\
ADS/JAO.ALMA\#2017.1.01101.S \\
ADS/JAO.ALMA\#2018.1.00596.S \\
ALMA is a partnership of ESO (representing its member states), NSF (USA) and NINS (Japan), together with NRC (Canada), MOST and ASIAA (Taiwan), and KASI (Republic of Korea), in cooperation with the Republic of Chile. The Joint ALMA Observatory is operated by ESO, AUI/NRAO and NAOJ. The National Radio Astronomy Observatory is a facility of the National Science Foundation operated under cooperative agreement by Associated Universities, Inc.

This work is based in part on observations made with the NASA/ESA/CSA James Webb Space Telescope associated with program \#2987 (PI: A. Leroy), as well as observations collected at the European Southern Observatory under ESO programs 108.2289 (PI: Congiu) and 0102.B-0078 (PI: Zschaechner). 

Support for US investigators in program \#2987 was provided by NASA through a grant from the Space Telescope Science Institute, which is operated by the Association of Universities for Research in Astronomy, Inc., under NASA contract NAS 5-03127.
FB acknowledges funding by the Deutsche Forschungsgemeinschaft (DFG, German Research Foundation) under Germany’s Excellence Strategy EXC 3037 -- 533607693 -- Our Dynamic Universe.
DC gratefully acknowledges the Collaborative Research Center 1601 (SFB 1601 sub-project B3) funded by the Deutsche Forschungsgemeinschaft (DFG, German Research Foundation) -- 500700252.
SCOG acknowledges financial support from the ERC via Synergy Grant ``ECOGAL'' (project ID 855130) and from the German Excellence Strategy via the Heidelberg Cluster ``STRUCTURES'' (EXC 2181 -- 390900948).
KG is supported by the Australian Research Council through the Discovery Early Career Researcher Award (DECRA) Fellowship (project number DE220100766) funded by the Australian Government. 
TGW gratefully acknowledges support from the UK ALMA Regional Centre (ARC) Node, which is supported by the Science and Technology Facilities Council grant number ST/Y004108/1. 

Claude Code (Opus 4.8, 5, and 5.5) was used for code development and minor revisions of prose and grammar. These tools were treated as consultants, and suggestions were closely scrutinized and only accepted when deemed reliable by a human expert. 

\end{acknowledgments}

\vspace{5mm}
\facilities{ALMA, JWST, VLT:Yepun}

\software{Astropy \citep{astropy:2013, astropy:2018, astropy:2022}, Matplotlib \citep{Hunter:2007}, NumPy \citep{Harris:2020}, SciPy \citep{scipy:2020}} 

\appendix

\section{Inclination}
\label{app:inclination}

\begin{figure*}[ht]
    \centering
    \includegraphics[width=0.75\linewidth]{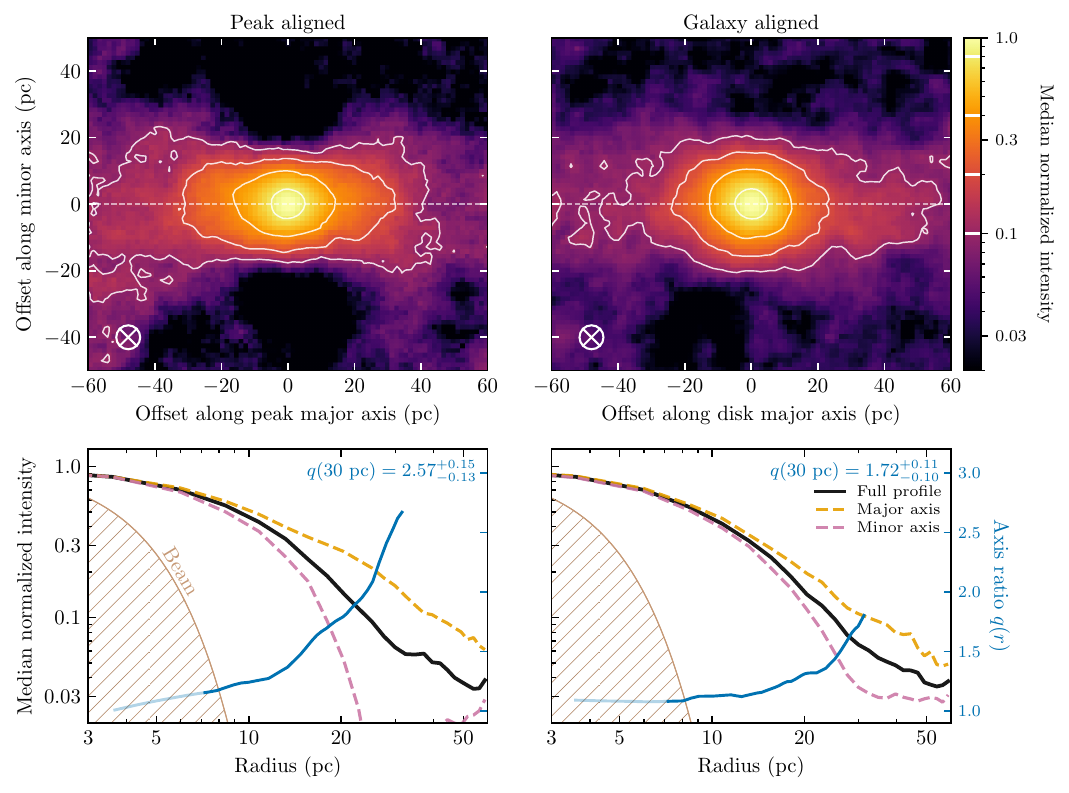}
    \caption{
        Stacked profiles rotated to align with each peak's position angle (left column) or to NGC~253's major axis (right column). 
        \textbf{Top row:} Median stacks of the velocity-masked, background-subtracted, peak-normalized moment~0 cutouts of all 215 CO peaks. Contours are shown at 0.1, 0.2, 0.4, and 0.8 times the central intensity, with the beam FWHM indicated. 
        \textbf{Bottom row:} Median radial profiles of the stack over the full azimuthal range as well as the major and minor axes, with the axis ratio within 30~pc plotted as in Fig.~\ref{fig:stacked_profiles}. 
    }
    \label{fig:inclination}
\end{figure*}

NGC~253's relatively high inclination \citep[$i=76^\circ$,][]{McCormick:2013} means that each line of sight traverses a long path through the molecular disk. For the $\sim100$~pc FWHM ($\sigma_z \approx 40$~pc) molecular gas scale height estimated for this region by \citetalias{Oakes:2025} and assuming a simple plane-parallel geometry, sight lines can cross $2\,\sigma_z \tan i \approx 340$~pc of significant emission. The spectral masking described in \S\ref{subsec:catalog} removes kinematically distinct emission superposed on each peak, but cannot exclude co-moving gas. Here we characterize the residual projection signature on the masked maps empirically. 

The elongation of individual peaks in our catalog is weakly but coherently aligned with NGC~253's disk, consistent with the effects of in-plane projection or suggestive of filamentary structure with a preferential, disk-parallel axis \citep{Zucker:2018, Krahm:2026} or envelopes flattened by anisotropic galactic forcing \citep{Meidt:2025}. Comparing each peak's second-moment position angle (\S\ref{subsec:profiles}) to the disk major axis \citep[$\mathrm{PA}\approx51^\circ$,][]{Jarrett:2003}, the orientations cluster about the latter with a mean offset of $-7^{+4}_{-4}\,^\circ$ while a Rayleigh test on the doubled angles \citep{Fisher:1996} confirms they are non-uniformly distributed at high significance ($p_\mathrm{R} < 10^{-10}$). This is more significant clustering than found by \citetalias{Oakes:2025} (their Appendix D) because their dendrogram leaves typically exhibit smaller radii of $\sim10$~pc. In \S\ref{subsec:geometries}, we show that these inner regions tend to be more symmetrical, partially due to the circular beam. At 30~pc, our median $q\approx2.4$ begins to approach the thin-layer limit of $\sec i \approx 4.1$, which describes strongly flattened structures confined to the disk plane. 

In Fig.~\ref{fig:inclination} we show the median peak structure over the velocity-masked, background-subtracted moment~0 maps of all 215 peaks, each normalized to its central maximum. When each peak is rotated to align its position angle (highlighting maximum extended structure by construction), a filamentary ridge is visible at 10--20\% of the central intensity. Rotated to align with the galaxy position angle instead, the ridge becomes less significant, though still apparent. In the disk frame, $q(\mathrm{30~pc})=1.72^{+0.11}_{-0.10}$ lands well below the peak-frame $q(\mathrm{30~pc})=2.56^{+0.15}_{-0.13}$ but remains significantly elongated. Roughly half of the peak-frame elongation ($q-1$) can be attributed to a disk-coherent component. Projection thus imposes a modest anisotropy on our sample, increasingly significant toward the faint outskirts of profiles. Because all peaks share a global inclination, this effect cannot drive the differential trends or correlations with \ha\ and 21~\micron\ association that we present in \S\ref{subsec:sf_trends}. Our velocity masking is a reasonably effective, though necessarily incomplete, control for the effects of a highly inclined view. 

\section{Uncertainties on fit parameters}
\label{app:uncertainties}

Parameter errors taken from the covariance matrix of an unweighted least-squares fit to the stacked profile fail to realistically capture our uncertainties, since they treat the radial bins as fully independent and the peak sample as fixed. In this appendix, we rigorously characterize the uncertainty budget of the stacked-profile fits with three tests, collected in Table~\ref{tab:profile_fits}: the statistical and sampling uncertainty, systematic variation under our methodological choices, and the recovery bias of the pipeline itself. 

We measure the statistical uncertainty with a nonparametric bootstrap over the peak catalog, drawing 1000 resamples of the 215 peaks with replacement and re-stacking and refitting each realization using the pipeline of \S\ref{subsec:geometries}. This approach propagates bin-to-bin correlations and per-peak noise into the distributions. Every fit converges successfully with no parameter at its bound. The resulting asymmetric uncertainties (16--84\% range) on our fit parameters are comparable in magnitude to the covariance errors, but the underlying distributions are mildly skewed toward shallower slopes and smaller break radii. 

To assess the systematic impact of a range of plausible methodological choices, we repeat the analysis under the following six pipeline variants, including the fiducial: replacing the sigma-clipped background estimator with a flat 10th percentile of each profile, or with its median at $r>30$~pc; omitting background subtraction entirely and instead fitting models with a free constant; stacking before, rather than after, normalization; and estimating and subtracting the background from the stacked profile rather than peak by peak. Table~\ref{tab:profile_fits} lists the full range of each parameter across the variations. These ranges should not be combined with the statistical uncertainty \textit{per se}, but rather serve as a conservative test of methodological independence in our qualitative description of profile geometries. Across every variant, two-component models remain strongly preferred ($\Delta\mathrm{BIC}\geq40$), but the preference between the broken power law and double Gaussian is less robust. The inner power-law slope is stable ($\gamma_\mathrm{in}=0.60$--0.78), while the outer slope is sensitive to the background treatment ($\gamma_\mathrm{out}=1.43$--3.14).

Finally, we quantify the bias imposed by the stacking and fitting procedure by injecting the best-fit models and evaluating them through the same forward model as \S\ref{subsec:geometries}. We construct 200 realizations for each equation, each stacking 215 synthetic profiles built by adding residuals drawn from profiles in the observed stack, thereby preserving realistic peak-to-peak diversity and noise. Refitting the synthetic stacks recovers the input parameters to within $\lesssim35\%$ of the statistical uncertainty in all cases ($\lesssim15\%$ for the Gaussian and single power-law models), which validates our approach to stacking and fitting the data. The single power-law injections, which contain no intrinsic break, also confirm that no realization introduces a spurious break in terms of $\Delta$BIC or $\gamma_\mathrm{out}-\gamma_\mathrm{in}$.

\section{Optical depth, excitation, and abundance effects}
\label{app:isotopologue}

The trends described in \S\ref{subsec:geometries} and \S\ref{subsec:sf_trends} are measured in CO(2--1) intensity; as rank correlations and profile statistics, they stand irrespective of physical interpretation. Whether brighter CO peaks contain correspondingly more molecular gas, however, depends on two effects, both sensitive to the hard radiation fields near sites of active star formation \citep{Schinnerer:2024}: (i) the optical depth and CO abundance, which set the \twco\ intensity at fixed column, and (ii) the line ratio $R_{21}$ and the conversion factor $X_\mathrm{CO}$, which set the CO(2--1)-to-mass scaling. We test the former directly using \thco\ data, and bound the latter from our calibration and the literature.

\begin{figure}[ht]
    \centering
    \includegraphics[width=0.95\linewidth]{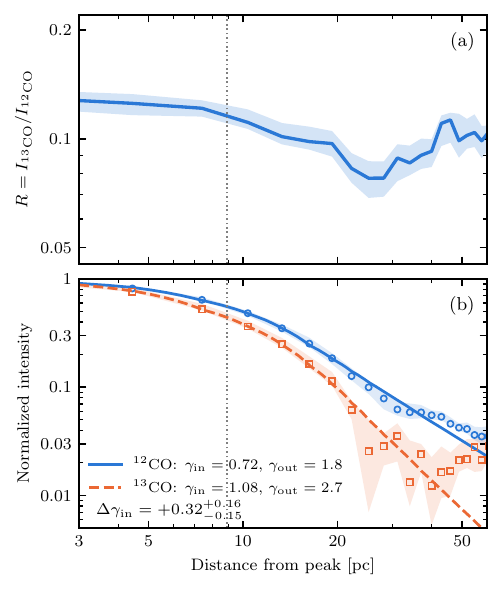}
    \caption{
        Comparing the radial profiles of \thcoto\ and \twcoto\ over all 215 peaks. Both lines are integrated over the same velocity windows (\S\ref{subsec:catalog}), with \twco\ convolved to the $0\farcs52\approx8.9$~pc \thco\ beam (dotted line). Shaded bands show 16--84\% bootstrap ranges over peaks. 
        (a) Ratio $R=I_\mathrm{^{13}CO}/I_\mathrm{^{12}CO}$ of the median stacked profiles, before background subtraction. Optically thin emission would give $R\approx0.016$--0.033 for the $^{12}$C/$^{13}$C abundance ratios of 30--60 expected at our galactocentric radii \citep{Milam:2005}. 
        (b) Background-subtracted median stacks for each line, normalized to their central bin, with beam-convolved broken power-law fits (Eq.~\ref{eq:powerlaw_two}) as in Fig.~\ref{fig:stacked_profiles}. Inside the break, \thco\ is steeper than \twco\ by $\Delta\gamma_\mathrm{in}=+0.32^{+0.16}_{-0.15}$, from a paired bootstrap over peaks.
    }
    \label{fig:isotopologue}
\end{figure}

\paragraph{Optical depth}
\thco\ is optically thinner than the \twco\ line, and its emissivity per molecule varies little over $T\approx10$--40~K, so it traces the gas column where \twco\ saturates. 
Our ALMA program provides matched \thcoto\ data with a resolution of $0\farcs52\approx8.9$~pc. Using the same peak positions, velocity masks, and stacking procedure as for \twco\ (\S\ref{sec:methods}), we compare the line ratio $R=I_\mathrm{^{13}CO}/I_\mathrm{^{12}CO}$ of the median stacked profiles, before background subtraction, in Fig.~\ref{fig:isotopologue}a. We convolve the beams to match. The raw ratio ranges from 0.08--0.13, comparable to GMC-scale values in NGC~300 \citep{Faesi:2016} and kpc-scale measurements in other nearby disks \citep{Morokuma-Matsui:2020}. Typical abundance assumptions ($^{12}\mathrm{C}/^{13}\mathrm{C}=30$--60; e.g., \citealp{Milam:2005} in the Milky Way at $R_\mathrm{gal}=2$--5~kpc) suggest that this ratio should be closer to 0.016--0.033, so \twco\ is evidently thick throughout most of our observations. Within the median peak spectrum, $R$ is highest at line centers and we see \twco\ lines that are $\sim1.3\times$ broader than those of \thco, implying partial saturation that increases toward brighter peaks. Under the assumptions of shared LTE excitation and a shared beam filling factor, \thco\ appears optically thin at every peak: a standard derivation \citep{Wilson:2013} gives a line-centered $\tau_{13} = 0.17^{+0.13}_{-0.10}$ (median and 16--84\% range), implying $\tau_{12} \approx 5$--10. This is likely a lower limit, as subthermal excitation or varying clumpiness for \thco\ should raise $\tau_{13}$ \citep[e.g.,][]{Padoan:2000}; however, we note that these values represent the opacities at our line peaks, and thus should fall beyond the profile centers. 

\paragraph{Comparing isotopologues}
To constrain how this could affect our results, in Fig.~\ref{fig:isotopologue}b we compare normalized radial intensity profiles of beam-matched \twco\ and \thco\ with a broken power-law fit (Eq.~\ref{eq:powerlaw_two}). The \thco\ profiles are steeper, with a best-fit $\gamma_\mathrm{in}=1.08$ (vs. $0.72$ for convolved \twco), but $\gamma_\mathrm{out}$ also steepens to 2.7 (vs. $1.8$ for \twco) so that the inner/outer break remains highly significant. Using a paired 500-sample bootstrap over the peaks, we find $\Delta\gamma_\mathrm{in}=+0.32^{+0.16}_{-0.15}$. These results are consistent with optically thick \twco\ towards peak centers, suggesting our reported $\gamma_\mathrm{in,^{12}CO}$ is an underestimate and the corrected slope may sit closer to $\gamma_\mathrm{in}\sim1$ ($\alpha_\mathrm{in}\sim2$). Radial declines in \thco\ excitation or abundance could steepen the \thco\ profile, so the true slope likely lies between the two. Due to the fainter nature of the \thco\ line, the data fall to noise beyond $\sim30$~pc. 

We also compare the observed correlations with star formation tracers reported in \S\ref{subsec:sf_trends} between the different isotopologues. If \twco\ brightens at fixed column near star formation through heating of the optically thick line, or if \thco\ is depleted there by selective photodissociation or suppressed fractionation, $R$ should fall where the star formation tracers are brighter. Instead, we find that \thco\ traces \ha\ and 21~\micron\ emission at least as strongly as \twco, with $\rho_\mathrm{H\alpha}^{13}=0.44$ (against 0.39) and $\rho_\mathrm{21\mu m}^{13}=0.58$ (against 0.59). $R$ rises toward both tracers even at fixed $I_{12}$: controlling for $I_{12}$ via partial correlation coefficients, $\rho_\mathrm{H\alpha}^{R}=0.22$ and $\rho_\mathrm{21\mu m}^{R}=0.23$ ($p<10^{-3}$). This rise reflects either greater \twco\ saturation in star-forming peaks or enhanced \thco\ abundance near star formation \citep{Ripple:2013}. The reported \twco\ brightness excess is therefore conservative and likely understates the true column contrast. 

We also test whether opacity contributes to the disruption and morphology metrics presented in Table~\ref{tab:correlations} by adding $R(0)$ as a second control alongside $I_\mathrm{CO}(0)$. The \ha\ partial correlations are consistent in $\rho$ (scatter $+0.20$, asymmetry $+0.25$, elongation $+0.20$, $p\leq0.004$). For 21~\micron, asymmetry stays significant ($+0.23$) while scatter and elongation, already not significant or only marginally so, weaken further ($+0.06$, $+0.10$). We conclude that the increase in morphological disruption seen near \ha\ but not 21~\micron\ is not driven by central opacity variations and instead reflects the molecular gas column densities. 

\paragraph{Excitation and $\alpha_\mathrm{CO}$}
Within nearby galaxy disks, $R_{21}\approx0.5$--0.8 and rises weakly with local star formation activity, though no extragalactic measurement resolves it below $\sim100$~pc \citep{denBrok:2021, Leroy:2022, denBrok:2025}. In the Milky Way, only strongly heated gas approaches $R_{21}\sim1$ \citep{Sakamoto:1997, Nishimura:2015}, and the shielded phase traced by CO is itself relatively insensitive to radiation field strength \citep{Penaloza:2018}. Our adopted $R_{21}=0.615$ is calibrated against the best available CO(1--0) data for this field (\citealp{Sorai:2000}; \citealp{Kuno:2007}; \citetalias{Oakes:2025}), which (though unresolved) accounts for the large-scale impact of the starburst environment. Peak-to-peak deviations could bias our trends by at most $\sim0.2$~dex if star-formation-bright peaks were fully thermalized, and $\lesssim0.1$~dex over the observed extragalactic range within disks. Furthermore, for $\alpha_\mathrm{CO}\propto n^{1/2}~T_\mathrm{ex}^{-1}$ \citep{Bolatto:2013b}, elevated temperatures near star formation should offset increases in $\alpha_\mathrm{CO}$ from higher densities and larger CO-dark envelopes. Dust-based measurements find $\alpha_\mathrm{CO}$ roughly flat with $\Sigma_\mathrm{SFR}$ outside galaxy centers \citep{Sandstrom:2013}, while resolved Galactic clouds show factor of a few variations with the column and radiation field. These variations are concentrated in CO-dark envelopes over shielded interiors \citep{Lee:2014, Kong:2015}, a bias that would suppress and not enhance CO brightness near heated peaks. 

\section{Peak catalog}
\label{app:catalog}

Table~\ref{tab:peak_catalog} lists properties of all 215 CO peaks, including their centers, the \texttt{scousepy} parameters and velocity window that define each spectrally masked map (\S\ref{subsec:catalog}), and the per-peak quantities behind Table~\ref{tab:correlations}.

\begin{figure*}[ht]
    \centering
    \includegraphics[width=0.95\linewidth]{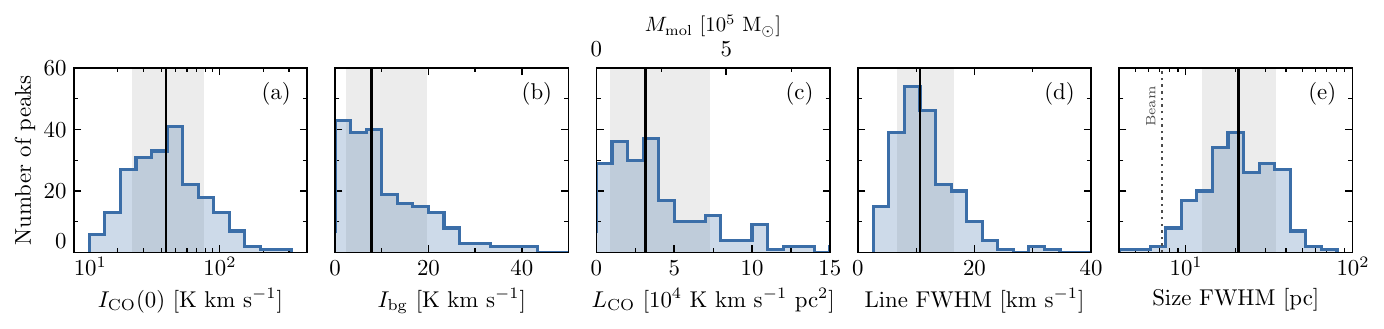}
    \caption{
    Physical properties for the 215 CO peaks (\S\ref{subsec:overview}):
    (a) Central intensity, the background-subtracted median within $\theta_\mathrm{beam}/2$; (b) local $2\sigma$-clipped background; (c) background-subtracted luminosity within 30~pc, with the corresponding molecular gas mass on the top axis; (d) Gaussian FWHM of the primary velocity component; and (e) size FWHM from beam-convolved Gaussian fits, with the beam FWHM marked. Black lines and gray bands show the sample median and 16--84th percentiles. 
    }
    \label{fig:peak_catalog_histograms}
\end{figure*}

Figure~\ref{fig:peak_catalog_histograms} shows the distributions of the peak properties summarized in \S\ref{subsec:overview}. Each is single-peaked and skewed toward high values. 

\setlength{\tabcolsep}{2.5pt}
\begin{deluxetable*}{rccccccccccccccc}
\tabletypesize{\scriptsize}
\tablecaption{Properties of the CO peaks\label{tab:peak_catalog}}
\tablewidth{0pt}
\tablehead{
    \colhead{ID} & \colhead{R.A.} & \colhead{Decl.} & \colhead{SNR$_\mathrm{fit}$} & \colhead{$\alpha_\mathrm{fit}$} & \colhead{$v_\mathrm{min}$} & \colhead{$v_\mathrm{max}$} & \colhead{$I_\mathrm{CO}(0)$} & \colhead{$I_\mathrm{bg}$} & \colhead{PA} & \colhead{$F_{\mathrm{H}\alpha}$} & \colhead{$I_{21\,\mu\mathrm{m}}$} & \colhead{MCI} & \colhead{Scatter} & \colhead{Asym.} & \colhead{$q_\mathrm{dec}$} \\
    \colhead{} & \colhead{[deg]} & \colhead{[deg]} & \colhead{} & \colhead{[chan.]} & \colhead{[km~s$^{-1}$]} & \colhead{[km~s$^{-1}$]} & \colhead{[K~km~s$^{-1}$]} & \colhead{[K~km~s$^{-1}$]} & \colhead{[deg]} & \colhead{[cgs]} & \colhead{[MJy~sr$^{-1}$]} & \colhead{} & \colhead{} & \colhead{} & \colhead{}
}
\startdata
    0 & 11.920529 & $-$25.271883 & 3 & 3.00 & 75.1 & 99.1 & 45.0 & 2.3 & 41.3 & $4.98\times10^{6}$ & 18.45 & 0.661 & 4.214 & 0.551 & 1.68 \\
    1 & 11.918465 & $-$25.270180 & 3 & 3.00 & 92.0 & 151.4 & 25.6 & 3.0 & 143.2 & $6.57\times10^{5}$ & 8.49 & 0.612 & 1.538 & 0.313 & 1.35 \\
    2 & 11.912866 & $-$25.270063 & 3 & 3.00 & 21.0 & 77.8 & 32.4 & $-$1.6 & 38.9 & $3.29\times10^{5}$ & 3.99 & 0.531 & 0.506 & 0.216 & 1.42 \\
    3 & 11.921716 & $-$25.269433 & 2 & 3.49 & 21.3 & 131.6 & 25.5 & 5.9 & 44.0 & $3.47\times10^{6}$ & 16.00 & 0.637 & 1.089 & 0.391 & 1.47 \\
    4 & 11.915885 & $-$25.269037 & 3 & 3.00 & 33.6 & 78.8 & 26.6 & 1.7 & 54.9 & $3.81\times10^{5}$ & 6.61 & 0.521 & 0.634 & 0.268 & 1.40 \\
    5 & 11.921845 & $-$25.268827 & 3 & 3.00 & 61.4 & 93.3 & 29.9 & 5.3 & 63.8 & $1.81\times10^{6}$ & 17.84 & 0.578 & 3.168 & 0.455 & 1.24 \\
    6 & 11.923522 & $-$25.268803 & 3 & 3.00 & 58.4 & 97.2 & 139.9 & $-$3.8 & 177.2 & $1.95\times10^{7}$ & 68.68 & 1.657 & 1.684 & 0.524 & 1.43 \\
    7 & 11.920478 & $-$25.268593 & 3 & 3.00 & 52.5 & 90.8 & 30.0 & 5.1 & 118.4 & $1.16\times10^{6}$ & 11.00 & 0.639 & 1.508 & 0.231 & 1.03 \\
\enddata
\tablecomments{Table~\ref{tab:peak_catalog} is published in its entirety in machine-readable format; the first eight rows are shown here for guidance regarding its form and content. SNR$_\mathrm{fit}$ and $\alpha_\mathrm{fit}$ are the \texttt{scousepy} detection threshold and smoothing-kernel width (defaults: 3 and 3), and $v_\mathrm{min}$--$v_\mathrm{max}$ is the resulting integration window ($\pm5\,\sigma_v$ about the primary component; LSRK). $I_\mathrm{CO}(0)$ is measured within $\theta_\mathrm{beam}/2$ after subtracting the local background $I_\mathrm{bg}$. PA is the second-moment major axis, east of north. $F_{\mathrm{H}\alpha}$ (extinction-corrected, in $10^{-20}~\mathrm{erg~s^{-1}~cm^{-2}}$), $I_{21\,\mu\mathrm{m}}$ (mean surface brightness), and the structure metrics are measured within 30~pc, as defined in \S\ref{subsec:sf_trends}.}
\end{deluxetable*}

\bibliography{main}{}
\bibliographystyle{aasjournal}

\allauthors

\end{document}